\documentclass[12pt,reqno]{amsart}
\usepackage[letterpaper,margin=1.25in]{geometry}
\usepackage{amsmath,amssymb,amsthm,booktabs,tikz}
\usepackage{setspace}
\SetSinglespace{1.54}
\ifdefined\XeTeXrevision
  \usepackage[OT1]{fontenc}
  
\fi
\usepackage{mathpazo,microtype}
\usepackage{etoolbox,needspace}
\makeatletter
\patchcmd{\section}{\scshape}{\bfseries}{}{\PackageWarning{preamble}{Section heading patch failed}}
\renewcommand{\@secnumfont}{\bfseries}
\pretocmd{\subsection}{\if@nobreak\else\needspace{3\baselineskip}\fi}{}{}
\makeatother
\usepackage[authoryear,round]{natbib}
\usepackage[colorlinks=true,linkcolor=blue,citecolor=blue,urlcolor=blue,
            filecolor=blue,hyperfootnotes=false,breaklinks]{hyperref}
\patchcmd{\abstract}{\Small}{\normalsize}{}{\PackageWarning{preamble}{Abstract font patch failed}}
\theoremstyle{plain}
\newtheorem{theorem}{Theorem}
\newtheorem{corollary}{Corollary}
\newtheorem{proposition}{Proposition}
\newtheorem{lemma}{Lemma}

\newcommand{\pos}[1]{\left[#1\right]_{+}}
\newcommand{\D}{\mathcal D}
\newcommand{\M}{\mathcal M}
\hypersetup{pdfauthor={M. Bumin Yenmez},pdftitle={Self-Financing Efficient Trade in Networks}}
\title[Self-financing efficient trade in networks]{Self-Financing Efficient Trade in Networks}
\author{M. Bumin Yenmez}
\thanks{Department of Economics, Washington University in St.~Louis, USA;
Durham University, UK; and \"Ozye\u{g}in University, T\"urkiye.
Email: \texttt{bumin@wustl.edu}.}
\date{}
\begin{document}
\begin{abstract}
I derive the minimum outside budget for efficient trade in buyer--seller networks under dominant-strategy incentives and ex post participation. Each trader can trade at most once. Trades are public if their terms are known and private otherwise. With one private trade, each partner's minimum rent is at most the gain in surplus over the best public matching. Total surplus therefore covers both rents whenever public trades alone yield at least half the largest attainable surplus. With several private trades, different pairs can claim the same gain. I show that half guarantees self-financing for all trading terms if and only if the network passes the following test. For every ordered pair of disjoint private trades, removing the first seller and the second buyer must leave no public path between the other two traders. Without network restrictions, the required public share approaches one as the maximum number of simultaneous private trades grows.

\medskip\noindent
\emph{JEL classification}: C78, D47, D82.

\noindent
\emph{Keywords}: Self-financing implementation, trading networks, weak budget balance, ex post individual rationality.
\end{abstract}
\maketitle
\clearpage

\section{Introduction}

When is efficient trade self-financing under dominant-strategy incentives and ex post participation, and how much outside funding is needed otherwise? The answer can depend on which traders have access to public trades, whose terms are known. Consider two buyer--seller pairs who can trade through a clearinghouse. Each trader can trade at most once. On each trade, the buyer's value and the seller's cost range from zero to one. Suppose either buyer can also turn to the same alternative supplier for a known gain of one. Now consider a second market in which the public opportunity, also worth one, connects the buyer from the second pair to the seller from the first. In both markets public trade alone yields one, and the largest attainable surplus is two. The first market can finance efficient trade at every profile. The second needs an outside budget of two.

On a freight exchange, for example, the buyers are shippers and the sellers are carriers. Suppose each shipper has one load and each carrier can take one load. A scheduled delivery is public if its only benefit to the shipper is a known saving on a backup service and the carrier's cost is also known. On a private delivery, the shipper may privately know the value of an earlier arrival, the carrier may privately know the cost of a detour, or both may have private information. If at most one partner on each trade has private information, efficient trade is always self-financing, even when the informed partner varies across trades (\autoref{cor:oneinformed}).

A trader's \emph{minimum rent} is the least utility she must receive at a given profile for the clearinghouse to implement efficient trade in dominant strategies with ex post participation. A public trade can generate surplus for the clearinghouse and limit both private partners' rents. Suppose a shipper's value and a carrier's cost each range over \([0,1]\). When their trade yields one and no other delivery is possible, each must earn at least one. A public delivery worth one half between two other traders covers half the deficit. Give the original shipper access to a backup carrier worth the same amount instead. Each partner's minimum rent falls to one half. The exchange breaks even with the backup truck idle (\autoref{cor:one}).

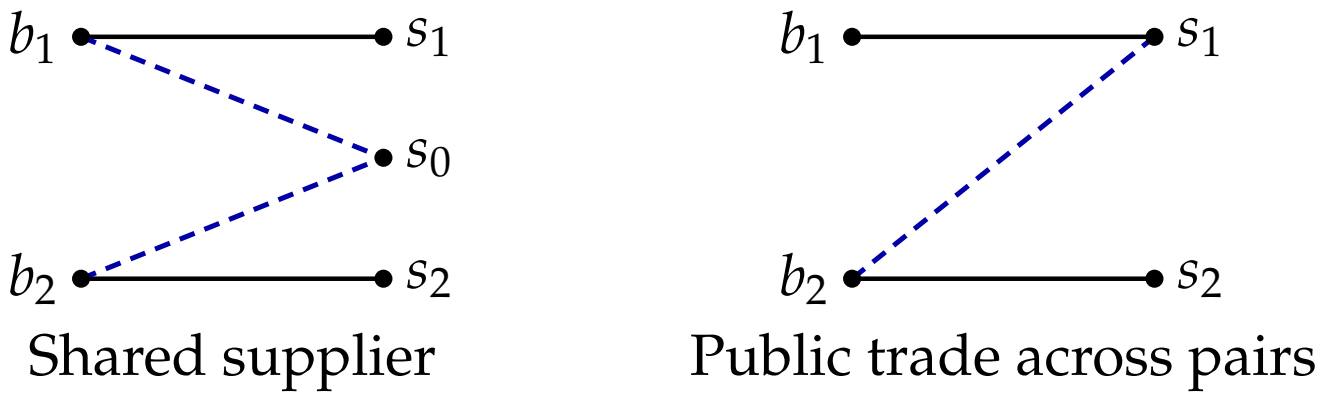
\begin{figure}[htbp]
\centering
\begin{tikzpicture}[x=1cm,y=1cm,private/.style={line width=0.85pt},
 public/.style={densely dashed,blue!65!black,line width=0.95pt},
 every node/.style={font=\small}]
\begin{scope}
 \draw[private] (0,1.6)--(2,1.6) (0,0)--(2,0);
 \draw[public] (0,1.6)--(2,.8) (0,0)--(2,.8);
 \foreach \x/\y in {0/1.6,2/1.6,0/0,2/0,2/.8} \fill (\x,\y) circle (1.7pt);
 \node[left] at (0,1.6) {$b_1$}; \node[left] at (0,0) {$b_2$};
 \node[right] at (2,1.6) {$s_1$}; \node[right] at (2,0) {$s_2$};
 \node[right] at (2,.8) {$s_0$};
 \node at (1,-.55) {Shared supplier};
\end{scope}
\begin{scope}[xshift=5.1cm]
 \draw[private] (0,1.6)--(2,1.6) (0,0)--(2,0);
 \draw[public] (0,0)--(2,1.6);
 \foreach \x/\y in {0/1.6,2/1.6,0/0,2/0} \fill (\x,\y) circle (1.7pt);
 \node[left] at (0,1.6) {$b_1$}; \node[left] at (0,0) {$b_2$};
 \node[right] at (2,1.6) {$s_1$}; \node[right] at (2,0) {$s_2$};
 \node at (1,-.55) {Public trade across pairs};
\end{scope}
\end{tikzpicture}
\caption{Two ways to offer a public alternative. Solid edges are private trades with value and cost intervals \([0,1]\). Dashed edges are public trades with a common known gain \(g\). When \(g=1\), the minimum outside budget is zero on the left and two on the right.}\label{fig:shared}
\end{figure}

In \autoref{fig:shared}, let \(g=1\). On the left, when the first private trade yields one and the second has its lowest gain, the second buyer can still use the public supplier. Surplus is two, enough to give both partners on the favorable trade one each. When both private trades yield one, either buyer can switch to the public supplier without reducing surplus. Neither pair needs a rent.

On the right, either private trade displaces the public trade. The first private trade worth one adds nothing to public surplus. Together the two trades raise surplus from one to two. Each trade therefore contributes one when added last. Each of the four traders must earn at least one, leaving the clearinghouse two units short.

Several private trades may each displace the same public alternative. How much surplus must public trades alone yield to guarantee self-financing? Public surplus is the most the clearinghouse can achieve using only trades whose terms are known. The largest attainable surplus is what it can achieve at the most favorable reports. Across networks with at most \(m\ge1\) simultaneous private trades, the sharp share of the largest attainable surplus is \(1-1/(2m)\) (\autoref{prop:unrestricted}). With a hundred private pairs, the threshold is 99.5 percent. Public trade can yield 99 out of a possible 100 units of surplus, yet the clearinghouse can still need all 100 units in outside funds.

\autoref{th:paths} characterizes the networks in which half suffices. Take two disjoint private trades and remove the seller on the first and the buyer on the second. Can the remaining buyer and seller reach each other through public trades? If the answer is no for every ordered pair, public surplus of at least half the largest attainable surplus guarantees self-financing for all trading terms. In these networks, the minimum outside budget is at most twice any shortfall from half. If such a path exists, some trading terms require a subsidy even when public trades yield exactly half the largest attainable surplus.

Why half? Each partner can have a claim to a private trade's entire marginal contribution. I show that the largest deficit under optimal transfers occurs at a profile supporting an efficient matching. Under the path condition, the marginal contributions of the private trades in that matching sum to at most \(W-A_0\), where \(W\) is surplus at that profile and \(A_0\) is public surplus. Required rents then total at most \(2(W-A_0)\). If public trades yield at least half the largest attainable surplus, these rents cannot exceed \(W\).

Although traders can report any values within their intervals, I show that one profile per matching of private trades suffices to determine the minimum outside budget. Set gains at their highest on those trades and at their lowest elsewhere. Each partner's minimum rent on a designated trade is the smaller of her interval width and the fall in surplus when the trade's gain returns to its minimum. The largest excess of these rents over surplus across such profiles, or zero if there is no excess, is the required budget (\autoref{th:interactions}).

At the profile supporting an efficient matching, the best replacement for each trade and its partners' reporting intervals determine that trade's contribution to the deficit (\autoref{th:matching}). They also determine both partners' payments when the rule selects that matching. Adding a trade with nonpositive minimum gain can only weakly increase the required budget (\autoref{cor:monotone}).

Unless stated otherwise, outside payoffs are zero. The clearinghouse can therefore hold a trader whose terms are known on every trade to zero utility. I also consider a buyer who can obtain part of the value of a public alternative without participating. The buyer's outside payoff raises the minimum signed deficit by the same amount (\autoref{cor:fallback}).

In \autoref{sec:general}, I derive the general budget formula and an exact test when assignment values vary freely over intervals. In the \hyperlink{supplement.start}{Online Supplement}, I study computation, common values across partners, production and public projects.

\subsection{Related literature}

In assignment markets, traders on the same side are substitutes and traders on opposite sides are complements \citep{Shapley62}. \citet[Lemma~3]{Yenmez2013} extends the substitutes result to disjoint sets of traders on the same side. \citet[Lemma~5]{DLMW} establish both comparisons for sets of traders, each drawn from one side.\footnote{Their assignment-market impossibility result assumes that every trader has a type that never trades efficiently. In \autoref{fig:shared}, a buyer who reports zero for her private trade can still trade efficiently with the public supplier.} Neither comparison applies directly when a private trade takes a buyer and a seller out of the public market together. Under the path condition of \autoref{th:paths}, the public surplus lost when a pair leaves is weakly larger if other disjoint private pairs have already left (\autoref{lem:publicpairs}).

At each profile, competitive prices can support any efficient matching in either market in \autoref{fig:shared} \citep[Theorems~1 and~3]{HKNOW}, yet at \(g=1\) only the market on the left admits self-financing implementation. In a Vickrey double auction for a homogeneous good, the deficit on each unit traded is at least the Walrasian price gap \citep[Theorem~1]{LM19}. When each trader owns and demands at most one object, \citet[Proposition~3]{DLM22} express the Vickrey--Clarke--Groves (VCG) deficit for a two-sided efficient allocation as the sum of the price gaps on traded objects. Surplus at a trader's least favorable report can exceed surplus in her absence. The clearinghouse can add the difference to her pivot charge while preserving ex post participation (\autoref{lem:budget} and \autoref{sec:matching}). When both sides value matches nonnegatively and each trader can report zero for every partner, these charges are nonnegative and efficient matching is self-financing, as in \citet[Theorem~1]{Yenmez2013}.

How much must the clearinghouse set aside to cover costs at every profile? \citet{MS} show that efficient bilateral trade can require a subsidy even under Bayesian incentives and interim participation. \citet[Theorem~5.1]{MM94} characterize when efficient mechanisms with dominant strategies and ex post participation can balance the budget in expectation. Here the clearinghouse must cover its costs at every profile. For a homogeneous good, \citet{LHB} minimize the worst deficit under interim participation. Requiring ex post participation can raise that minimum even with two buyers and one seller (Online Supplement, \hyperref[sec:scalar]{Section~\ref*{sec:scalar}}). With partner-specific values, a buyer can lower her report for one seller and still trade with another. At the supporting profiles that determine the budget, at most one of her reported values exceeds its lower bound. Her least favorable report therefore changes at most one gain (\autoref{th:interactions}).

\section{Trading networks and self-financing}\label{sec:half-surplus}

Buyers and sellers occupy the two sides of a finite bipartite graph \(G\) with edge set \(E\). Each agent can take part in at most one trade. A matching \(M\) generates surplus \(\sum_{e\in M}(b_e-c_e)\). An unmatched trader's value before transfers is zero. On edge \(e\), the buyer's value \(b_e\) ranges over \([\underline b_e,\bar b_e]\), and the seller's cost \(c_e\) over \([\underline c_e,\bar c_e]\). Each trader can report any vector in the product of her partner-specific intervals. Intervals may be singletons. Let \(\M\) denote all matchings, including the empty matching. The designer is a clearinghouse that bears no additional cost.

A trader's type lists her values or costs on all her trades. Every combination of types is admissible. Write \(\theta\) for a profile of types, \(\theta_{-i}\) for the types of traders other than \(i\), and \(W(\theta)\) for maximum surplus. The efficient rule selects a matching attaining \(W(\theta)\), breaking ties by a fixed order.

A buyer's utility is her value less her charge. A seller's utility is her receipt less her cost. A negative charge is a receipt. Unless stated otherwise, outside payoffs are zero. The clearinghouse must make truthful reporting a dominant strategy and give each trader at least her outside payoff at every profile. I call the latter requirement \emph{ex post participation}.

The \emph{signed deficit} is the clearinghouse's payments less its receipts. The clearinghouse may keep any excess receipts. Let \(K^*\) be the smallest nonnegative amount that suffices to cover the deficit at every profile under a mechanism meeting both requirements and implementing the efficient rule. Efficient trade is \emph{self-financing} if \(K^*=0\). Write \([z]_+=\max\{0,z\}\).

A trade is \emph{public} if its terms are known and \emph{private} if either partner's interval has positive width. A private trade is \emph{guaranteed with private terms} if its minimum gain is positive. Let \(A_0\) denote maximum surplus from public trades alone and \(W^{\max}=\max_\theta W(\theta)\) the largest attainable surplus.

A trader's \emph{minimum rent} at a profile is the smallest net utility that a mechanism implementing efficient matching in dominant strategies with ex post participation can leave her there. Since the clearinghouse bears no additional cost, the signed deficit equals the traders' total net utility less the surplus from trade.

The distinction between public and private trades concerns the information available to the clearinghouse. The budget calculation also accounts for how much private information a trader has. A trader's minimum rent never exceeds the width of her reporting interval on her assigned trade.

\subsection{How public opportunities finance a private trade}\label{sec:fallback}

When just one trade has private terms, two public matching problems determine the budget. One mechanism gives each trader her minimum rent at every profile, equal to the surplus lost when she reports her lowest values or highest costs (\autoref{lem:network}, derived from \autoref{lem:budget}).

\Needspace{5\baselineskip}
\begin{proposition}[One private trade]\label{cor:one}
Suppose buyer value and seller cost on one trade \(e\) range over \([0,w]\) and all other trades are public. Let \(B_0\) be maximum public surplus after removing the two partners on \(e\). Efficient matching admits self-financing implementation if and only if \(2A_0-B_0\ge w\). The minimum outside budget is \([w-2A_0+B_0]_+\).
\end{proposition}
\begin{proof}
At reports \(b,c\), maximum surplus is \(W=\max\{A_0,B_0+b-c\}\). Since \(A_0\ge B_0\), either private trader's worst report leaves welfare \(A_0\). All other traders have a single admissible type and earn zero under the optimal transfers. The two private traders each earn \(W-A_0\), leaving signed deficit \(W-2A_0\). Its largest value is \(\max\{-A_0,w+B_0-2A_0\}\), and \(A_0\ge0\).
\end{proof}

The public market's contribution to financing the private trade is
\[
  2A_0-B_0=\underbrace{A_0}_{\text{public surplus}}
             +\underbrace{(A_0-B_0)}_{\text{replacement value}}.
\]
The first term is what public trades yield on their own. The second is the part lost when the private partners leave the public market together. If the private trade takes place at \((w,0)\), the clearinghouse can recover this amount by reassigning traders when the private trade is lost. That possibility limits both partners' rents.

For example, let \(w=1\) and suppose there is just one public trade, worth \(g\ge0\). If it involves two other traders, \(A_0=B_0=g\) and the required budget is \([1-g]_+\). If it gives the original buyer a second supplier, \(A_0=g\) and \(B_0=0\). The budget is then \([1-2g]_+\). At \(g=1/2\), access to the second supplier suffices for self-financing.

Several public trades can together provide a replacement. Let buyer 1 and seller 1 form the private pair and take \(w=1\). Buyer 2 and seller 2 have a trade worth \(0.5\), and buyer 1 can trade with seller 2 for a gain of \(0.4\). Then \(A_0=B_0=0.5\) and the market needs \(0.5\) in outside funds. Add a trade between buyer 2 and a third seller with a known gain of \(0.4\). Now \(A_0=0.8\) and \(B_0=0.5\). When the private trade is lost, buyer 1 moves to seller 2 and buyer 2 moves to seller 3. Neither of these new assignments alone improves on the original public trade. Together they provide a replacement worth \(0.3\), and \(2A_0-B_0=1.1\) is sufficient to finance the market.

\section{When does public trade suffice?}\label{sec:guarantee}

With one private pair, a public alternative can limit both partners' rents. With several pairs, what matters is which public alternatives remain available when other pairs trade. I first ask what a clearinghouse can guarantee knowing only the two surplus levels and the maximum number of simultaneous private trades.

\subsection{A bound for all networks}\label{sec:unrestricted}

\begin{proposition}[A sharp bound across networks]\label{prop:unrestricted}
Let \(m\ge1\) be the largest number of pairwise disjoint private trades. Then
\[
 K^*\le \left[\min\left\{W^{\max},\ (2m-1)W^{\max}-2mA_0\right\}\right]_+ .
\]
For every positive integer \(m\) and every \(0\le A_0\le W^{\max}\), some network with these parameters attains the bound. The smallest share \(\alpha\) for which \(A_0\ge\alpha W^{\max}\) guarantees self-financing in every network with at most \(m\) simultaneous private trades is \(1-1/(2m)\).
\end{proposition}

The threshold rises from one half for one private trade to three quarters for two and approaches one as \(m\) grows. The cap at \(W^{\max}\) matters whenever \(A_0<(1-1/m)W^{\max}\).

\begin{figure}[htbp]
\centering
\begin{tikzpicture}[x=1cm,y=1cm,private/.style={line width=0.85pt},
 public/.style={densely dashed,blue!65!black,line width=0.95pt},every node/.style={font=\small}]
 \foreach \i/\xx in {1/0,2/2.6,3/5.2,4/7.8}{
   \coordinate (b\i) at (\xx,1.15);
   \coordinate (s\i) at (\xx,0);
   \draw[private] (b\i)--(s\i);
 }
 \foreach \i/\j in {1/2,2/3,3/4}{\draw[public] (s\i)--(b\j);}
 \foreach \i in {1,2,3,4}{
   \fill (b\i) circle(1.7pt) node[above] {$b_{\i}$};
   \fill (s\i) circle(1.7pt) node[below] {$s_{\i}$};
 }
\end{tikzpicture}
\caption{Four private pairs linked by three public trades. At the highest private gains, losing any solid edge reduces surplus from four to three, the value of the dashed edges together.}\label{fig:chain}
\end{figure}
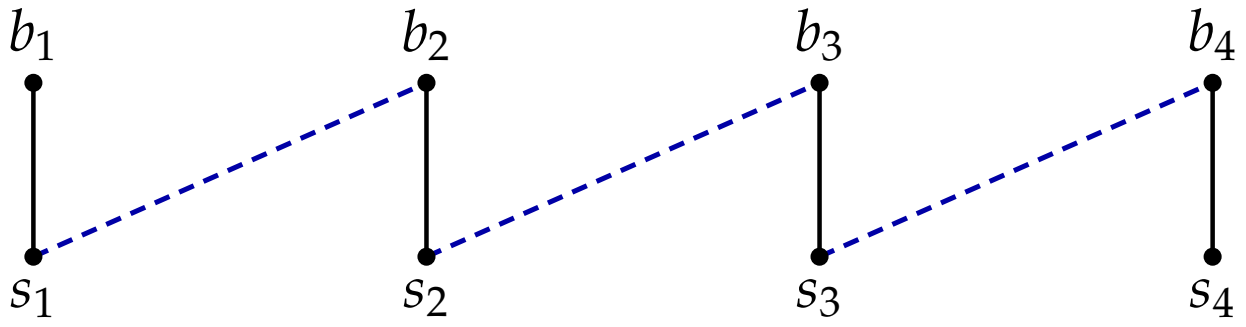

To see how large the budget can be, link \(m\ge2\) private pairs as in \autoref{fig:chain}. Each buyer's value and each seller's cost on her private trade range over \([0,1]\). Each public trade yields one. Public trades alone yield \(m-1\). When all private trades yield one, surplus is \(m\). Any of the \(2m\) traders can eliminate the entire one-unit improvement by changing her report. The minimum rent of each trader is one, so the market needs \(m\) units in outside funds. I prove the bound for arbitrary surplus levels in \autoref{sec:sharp-proof}.

\subsection{When half suffices}

The designation of a trade as private leaves open whether one or both partners have private information. The guarantee must hold for every choice of reporting intervals consistent with that designation.

A \emph{public path} is a path in the network whose edges are all public trades, and it passes through a trader if she is one of its vertices. The public link on the right of \autoref{fig:shared} can be part of a longer chain or itself be replaced by a public path. Which paths can defeat the half-surplus guarantee?

\Needspace{8.1\baselineskip}

\begin{theorem}[A network test for the half-surplus guarantee]\label{th:paths}
Fix a trading network and the designation of each trade as public or private. The following conditions are equivalent.
\begin{enumerate}
\item\label{cond:public-path} Every public path from the buyer on one private trade to the seller on a disjoint private trade passes through the seller on the first trade or the buyer on the second.
\item\label{cond:budget-bound} For all public gains and private intervals, \(K^*\le[W^{\max}-2A_0]_+\).
\item\label{cond:self-financing} For all such gains and intervals, efficient matching admits self-financing implementation whenever \(2A_0\ge W^{\max}\).
\end{enumerate}
\end{theorem}

To check the condition, take each pair of disjoint private trades in both orders. Delete the seller on the first and the buyer on the second. Test whether the other two traders are connected by public trades. If they are, there are terms at which public surplus is exactly half the largest attainable surplus and efficient trade needs outside funds. The same network may finance efficient trade at other terms.

In \autoref{sec:path-proof}, I show how the path condition limits what private traders can claim together. The condition holds automatically when public opportunities reach private traders on just one side.

\begin{corollary}[Public opportunities on one side]\label{cor:oneside}
If no seller on a private trade participates in a public trade, or if no buyer on a private trade does, then
\[
 K^*\le[W^{\max}-2A_0]_+.
\]
In particular, efficient matching admits self-financing implementation whenever public trades alone yield at least half the largest attainable surplus.
\end{corollary}

\begin{proof}
A public path from the buyer on one private trade to the seller on another begins with a public trade of that buyer and ends with a public trade of that seller. Under either restriction no such path exists, so \autoref{cond:public-path} holds. The bound then follows from \autoref{th:paths}.
\end{proof}

A trade with a guaranteed gain can still generate information rents when its terms are private. In \autoref{sec:limits}, I show why the test counts such a trade as private and characterize when the bound in \autoref{th:paths} is attained.

\section{Information rents and the minimum outside budget}\label{sec:rents}

\subsection{Which profiles determine the budget?}

Let \(\D(\theta)\) be the minimum signed deficit at \(\theta\) among mechanisms implementing efficient trade under the requirements of \autoref{sec:half-surplus}. A buyer's \emph{lowest type} has the lowest value for each seller. A seller's lowest type has the highest cost for each buyer. Let \(m_i(\theta_{-i})\) be maximum surplus when trader \(i\) reports her lowest type.

For any matching \(M\), form its \emph{supporting profile} \(s^M\) by setting buyer values at their upper endpoints and seller costs at their lower endpoints on \(M\), and reversing these choices off \(M\). At this profile each trader values her assignment in \(M\) as highly as possible relative to each alternative.

\begin{lemma}\label{lem:network}
At every profile \(\theta\), trader \(i\)'s minimum rent is \(W(\theta)-m_i(\theta_{-i})\). One mechanism attains all these rents simultaneously, so
\[
 \D(\theta)=\sum_i\big[W(\theta)-m_i(\theta_{-i})\big]-W(\theta).
\]
If \(M\) is efficient at \(\theta\), it is efficient at \(s^M\) and \(\D(\theta)\le\D(s^M)\).
\end{lemma}

\begin{proof}
The rent formula follows from \autoref{lem:budget} with zero clearinghouse cost. Each trader's lowest type minimizes the surplus of every matching. Since reports vary freely by partner, \(s^M\) satisfies \autoref{eq:support}, so the deficit comparison follows from \autoref{th:profiles}. It suffices to examine the supporting profiles of matchings efficient at those profiles.
\end{proof}

\begin{corollary}[One informed partner per trade]\label{cor:oneinformed}
Suppose that on every trade at least one partner's reporting interval has zero width. Then efficient matching admits self-financing implementation.
\end{corollary}

\begin{proof}
Fix a profile and an efficient matching. By \autoref{lem:network}, each trader's minimum rent equals the loss in surplus when she reports her lowest type. If an unmatched trader makes this report, the original matching still yields the same surplus. The same is true for a matched trader whose interval on her assigned trade has zero width. The other partner's minimum rent is at most the gain from that trade, since the clearinghouse can omit it and retain all other trades. Thus total minimum rent is at most the surplus from trade. By \autoref{lem:network}, the minimum signed deficit is nonpositive at every profile, so \(K^*=0\).
\end{proof}

The informed partner can be a buyer on one trade and a seller on another. A positive minimum deficit therefore requires a trade on which both partners have private information.

\subsection{The deficit from private trades}\label{sec:interactions}

Write \(u_e=\bar b_e-\underline c_e\) and \(l_e=\underline b_e-\bar c_e\) for the largest and smallest gains on \(e\). At \(s^M\) these gains are \(u_e\) on \(M\) and \(l_e\) elsewhere.

For a matching \(T\) of private trades, let \(F(T)=W(s^T)\). Thus \(F(T)\) is the surplus when the private trades in \(T\) have their highest gains and all other private trades have their lowest gains. In particular, \(F(\varnothing)\) can exceed the maximum public surplus \(A_0\), because some private trades remain profitable even at their lowest gains. Let \(d_e^B,d_e^S\) denote the widths of the buyer's value interval and the seller's cost interval, respectively. The marginal contribution of trade \(e\in T\) is \(\Delta_e(T)=F(T)-F(T\setminus\{e\})\). Here both partners on \(e\) return to their least favorable reports, and the trade remains available at its lowest gain. The trades in \(T\) are \emph{substitutes} if adding a trade increases surplus weakly less for a larger subset of \(T\) (\(F\) is submodular), and \emph{complements} if it increases surplus weakly more (\(F\) is supermodular).

\begin{theorem}[The deficit from several private trades]\label{th:interactions}
Let \(T\) be any matching of private trades. At \(s^T\), the minimum rents of the buyer and the seller on \(e\in T\) are \(\min\{d_e^B,\Delta_e(T)\}\) and \(\min\{d_e^S,\Delta_e(T)\}\), respectively, and every trader outside \(T\) has minimum rent zero. One mechanism leaves every trader her minimum rent at once. The minimum signed deficit at \(s^T\) is
\begin{align}
 D(T)&=2\sum_{e\in T}\Delta_e(T)-F(T)-\Gamma(T),\label{eq:interactions}\\
 \Gamma(T)&=\sum_{e\in T}\bigl([\Delta_e(T)-d_e^B]_+
                         +[\Delta_e(T)-d_e^S]_+\bigr).\notag
\end{align}
The minimum outside budget is \(K^*=[\max_T D(T)]_+\), where the maximum includes the empty matching. Efficient matching admits self-financing implementation if and only if \(F(T)+\Gamma(T)\ge 2\sum_{e\in T}\Delta_e(T)\) for every matching \(T\) of private trades.

If the trades in \(T\) are substitutes, then \(D(T)\le F(T)-2F(\varnothing)-\Gamma(T)\). If they are complements, the reverse inequality holds.
\end{theorem}

\begin{proof}
Fix \(T\) and \(e\in T\). Hold all other trades at their specified endpoints. Write \(x\) for the gain on \(e\). Efficient surplus as a function of \(x\) is \(\max\{R,H+x\}\), where \(R\) is the best surplus avoiding \(e\) and \(H\) is the best surplus on the network without its two endpoints. Reducing \(x\) from \(u_e\) by \(t\ge0\) reduces welfare by \(\min\{t,[H+u_e-R]_+\}\). Returning both reports to their worst values reduces \(x\) by \(d_e^B+d_e^S\), giving the welfare loss \(\Delta_e(T)\). Returning just one partner to her worst report therefore reduces welfare by \(\min\{d_e^B,\Delta_e(T)\}\) for the buyer and \(\min\{d_e^S,\Delta_e(T)\}\) for the seller. A matching uses each trader at most once, so all of that trader's other coordinates are already at their worst reports.

By \autoref{lem:network} these welfare losses are the two partners' minimum rents, and one mechanism leaves every trader her minimum rent at once. Every trader outside \(T\) is at her lowest type, so her minimum rent is zero. Summing rents and subtracting surplus gives \autoref{eq:interactions}. Every profile in this calculation is admissible. Conversely, by \autoref{lem:network}, some worst profile lies at the endpoints supporting an efficient matching. Taking its private trades for \(T\) gives precisely that profile, including when a private trade outside \(T\) has a positive minimum gain.

To compare separate contributions with their joint contribution, introduce the edges of \(T\) in any order and telescope \(F(T)-F(\varnothing)\). Under substitution, each increment is at least the marginal contribution of the same edge added last, \(\Delta_e(T)\). Under complementarity each increment is at most that marginal contribution. The two inequalities follow from \autoref{eq:interactions}.
\end{proof}

Each partner on a private trade can withhold favorable information about it up to the width of her interval, which is zero when her terms are known. If her interval is at least as wide as the trade's marginal contribution, her minimum rent is that contribution. Otherwise it is the width. Summed over both partners on every trade in \(T\), the shortfalls of the widths below the marginal contributions give \(\Gamma(T)\). Even when trades are complements, these rent reductions can bring the deficit below \(F(T)-2F(\varnothing)\). The deficit reaches or exceeds that benchmark exactly when
\[
 2\left(\sum_{e\in T}\Delta_e(T)-[F(T)-F(\varnothing)]\right)\ge\Gamma(T).
\]
The left side is twice the difference between the sum of the trades' marginal contributions, each computed as if the trade were added last, and their joint contribution \(F(T)-F(\varnothing)\). The factor of two reflects the two partners on each trade.

\subsection{Proof of the bound across networks}\label{sec:sharp-proof}

\begin{proof}[Proof of \autoref{prop:unrestricted}]
Fix a private matching \(T\) and an efficient matching at \(s^T\). For each \(e\in T\), returning \(e\) to its lowest gain leaves all public trades available, so \(\Delta_e(T)\le F(T)-A_0\). If the efficient matching omits \(e\), then \(\Delta_e(T)=0\). Otherwise, dropping \(e\) leaves the other trades feasible, so \(\Delta_e(T)\le u_e\). No trade in an efficient matching has negative gain. Hence
\[
 \sum_{e\in T}\Delta_e(T)\le \min\{F(T),\,m(F(T)-A_0)\}.
\]
By \autoref{th:interactions}, the minimum signed deficit \(D(T)\) is at most twice this sum less \(F(T)\). Both bounds increase with \(F(T)\), which cannot exceed \(W^{\max}\). Maximizing over \(T\) and taking the positive part gives the stated bound.

For sharpness, write \(w=W^{\max}>0\). Take \(m\ge2\) private pairs \((b_i,s_i)\), each with value and cost intervals \([0,x]\), where \(x=w/m\). Add a public trade \((b_{i+1},s_i)\) of gain \(y=A_0/(m-1)\) for each \(i=1,\ldots,m-1\). These are the only trades. Together the public trades yield \(A_0\). The private pairs form the unique perfect matching of the path, since \(b_1\) must trade with \(s_1\), then \(b_2\) with \(s_2\), and so on. Every other matching yields at most \((m-1)\max\{x,y\}\le w\).

At their highest gains the private pairs yield \(w\). Returning any one pair to its lowest gain reduces the weight of the perfect matching to \((m-2)x\). The best alternative yields exactly \(\max\{(m-1)x,A_0\}\), attained by the other private pairs or by all public trades. Each private trade therefore contributes \(\min\{x,w-A_0\}\) at the margin. Both partners have interval width \(x\), so by \autoref{th:interactions} the minimum signed deficit is
\[
 2m\min\{x,w-A_0\}-w=\min\{w,(2m-1)w-2mA_0\}.
\]
Its positive part attains the bound.

For \(m=1\), give the private pair intervals \([0,w]\) and its buyer a public alternative worth \(A_0\). At the highest private gain both minimum rents equal \(w-A_0\), giving a minimum signed deficit of \(w-2A_0\). If \(W^{\max}=0\), take \(m\) disjoint private pairs with values in \([0,1]\) and costs in \([1,2]\). All gains are nonpositive, so \(A_0=K^*=0\).

Networks with no private trades are self-financing. For \(w>0\) the bound is weakly increasing in \(m\) and vanishes exactly when \(A_0/w\ge1-1/(2m)\). Sharpness gives the threshold.
\end{proof}

\subsection{Proof of the network characterization}\label{sec:path-proof}

For a matching \(T\) of private trades and a subset \(S\subseteq T\), let \(h(S)\) be maximum public surplus after removing the endpoints of \(S\). Let \(\Phi(S)=\sum_{e\in S}u_e+h(S)\) be the most surplus attainable using exactly the private trades in \(S\), at their highest gains, together with public trades. Thus \(\Phi(\varnothing)=A_0\).

To prove \autoref{lem:publicpairs}, I superimpose the optimal public matchings before and after removing the endpoints of two disjoint private trades. The path condition ensures that no alternating path in their union joins an endpoint of one trade to an endpoint of the other.

\begin{lemma}\label{lem:publicpairs}
Under \autoref{cond:public-path} of \autoref{th:paths}, \(h\) is submodular on the subsets of every matching of private trades.
\end{lemma}

\begin{proof}
Fix a private matching \(T\), a subset \(S\subseteq T\), and distinct \(e,f\in T\setminus S\). On the public graph remaining after removal of the endpoints of \(S\), take optimal matchings before and after removal of the four endpoints of \(e,f\). Their union, retaining two copies of common edges, consists of alternating paths and even cycles. Each of the four endpoints of \(e,f\) is either isolated or at the end of a path, where its incident edge belongs to the first matching. A path joining an endpoint of \(e\) to an endpoint of \(f\) would therefore start and end in the first matching, have odd length, and join opposite sides. In particular, two buyers or two sellers cannot be its endpoints. Its interior avoids all four endpoints. A public path in this reduced graph is also a public path in the original network, so \autoref{cond:public-path} excludes it.

The two alternating edge classes on each component can now be assigned to two new matchings. On any path meeting \(e\), give the edges of the first matching to the new matching that avoids \(f\). Reverse this choice on paths meeting \(f\), and use either assignment elsewhere. One new matching avoids \(e\), the other avoids \(f\), and their weights sum to \(h(S)+h(S\cup\{e,f\})\). Thus
\[
 h(S\cup\{e\})+h(S\cup\{f\})\ge h(S)+h(S\cup\{e,f\}).\qedhere
\]
\end{proof}

\begin{proof}[Proof of \autoref{th:paths}]
Suppose \autoref{cond:public-path} holds. By \autoref{lem:publicpairs}, adding the private gains to \(h\) preserves submodularity, so \(\Phi\) is submodular on the subsets of every matching of private trades. For every such subset \(S\), the trades that attain \(\Phi(S)\) are feasible at \(s^S\), so \(F(S)\ge\Phi(S)\). This inequality allows private trades outside \(S\) to remain profitable at their lowest gains.

Fix a matching \(T\) of private trades with \(F(T)=\Phi(T)\), a trade \(e\in T\), and a subset \(S\subseteq T\setminus\{e\}\). The first inequality below follows from \(F(T)=\Phi(T)\) and \(F(T\setminus\{e\})\ge\Phi(T\setminus\{e\})\), and the other two follow from submodularity:
\begin{equation}\label{eq:chain}
\Delta_e(T)\le\Phi(T)-\Phi(T\setminus\{e\})\le\Phi(S\cup\{e\})-\Phi(S)\le\Phi(\{e\})-A_0 .
\end{equation}
Add the trades of \(T\) one at a time in any order, and let \(S\) consist of the trades that precede \(e\). The increments \(\Phi(S\cup\{e\})-\Phi(S)\) then sum to \(\Phi(T)-A_0\), so
\[
\sum_{e\in T}\Delta_e(T)\le\Phi(T)-A_0=F(T)-A_0 .
\]

By \autoref{lem:network}, some worst profile supports an efficient matching \(M\). Let \(T\) be the private trades in \(M\), so that \(s^M=s^T\). Since \(M\) is efficient at \(s^T\), \(F(T)\) equals its weight, which is at most \(\Phi(T)\). Hence \(F(T)=\Phi(T)\), and the last display applies to \(T\). By \autoref{eq:interactions},
\[
D(T)=2\sum_{e\in T}\Delta_e(T)-F(T)-\Gamma(T)\le F(T)-2A_0-\Gamma(T)\le W^{\max}-2A_0 .
\]
Taking positive parts gives \autoref{cond:budget-bound}, which implies \autoref{cond:self-financing}.

Finally, if \autoref{cond:public-path} fails, choose a witnessing public path of length \(2k+1\) for disjoint private trades \(e,f\). Give each path edge a known gain of one and every other public edge gain zero. Give both partners on each of \(e,f\) the interval \([0,w]\) with \(w=1+k/2\), and make every other private trade strictly unprofitable at all reports. The path yields \(k+1\) public trades. Using just one favorable private trade removes one end of the path, leaving \(2k\) public edges and a maximum matching of size \(k\). Removing both ends also leaves a maximum matching of size \(k\), including the case \(k=0\). The other endpoints of \(e,f\) lie outside the path. Any public chord has zero gain and any private chord is unprofitable. Maximum surplus is therefore \(k+1\) with neither private trade favorable, \(w+k\) with one favorable, and \(2w+k\) with both favorable. These values allow ties when \(k=0\). It follows that \(W^{\max}=2w+k=2A_0\). At the profile with both favorable, each of the four private partners earns \(w\). Its signed deficit is \(4w-(2w+k)=2\), so \autoref{cond:self-financing} fails.
\end{proof}

The same obstruction characterizes when \(\Phi\) is submodular on the subsets of every private matching for every choice of gains. In the path construction, \(\Phi(\varnothing)+\Phi(\{e,f\})\) exceeds \(\Phi(\{e\})+\Phi(\{f\})\) by one.

\subsection{When is the half-surplus bound attained?}\label{sec:limits}

Under the path condition, attaining the bound turns on one comparison per trade: its marginal contribution against the surplus it adds, at its highest gain, to public trade alone.

\Needspace{10\baselineskip}
\begin{proposition}\label{prop:equality}
Suppose \autoref{cond:public-path} of \autoref{th:paths} holds and \(W^{\max}>2A_0\). Then \(K^*=W^{\max}-2A_0\) if and only if some matching \(T\) of private trades satisfies the following three conditions.
\begin{enumerate}
\item The trades in \(T\), together with public trades, attain the largest attainable surplus: \(\Phi(T)=W^{\max}\).
\item For every \(e\in T\), returning \(e\) to its lowest gain loses exactly the surplus that \(e\) adds, at its highest gain, to public trade alone: \(\Delta_e(T)=\Phi(\{e\})-A_0\).
\item Both partners' interval widths are at least \(\Delta_e(T)\) on every trade \(e\in T\).
\end{enumerate}
\end{proposition}

\begin{proof}
Suppose \(K^*=W^{\max}-2A_0\). Take \(T\) as in the proof of \autoref{th:paths}, the private trades of an efficient matching at a worst profile. Then \(F(T)=\Phi(T)\), and \(D(T)=K^*\) because \(K^*>0\). Equality throughout the last display of that proof requires \(F(T)=W^{\max}\), \(\Gamma(T)=0\), and \(\sum_{e\in T}\Delta_e(T)=\Phi(T)-A_0\). By the last equality and \autoref{eq:chain}, \(\Delta_e(T)=\Phi(S\cup\{e\})-\Phi(S)\) whenever \(S\) consists of the trades that precede \(e\) in some order. Placing \(e\) first gives the second condition. The first condition follows from \(\Phi(T)=F(T)=W^{\max}\), and the third from \(\Gamma(T)=0\).

Conversely, suppose \(T\) satisfies the three conditions. Since \(\Phi(T)\le F(T)\le W^{\max}\), the first condition gives \(F(T)=\Phi(T)=W^{\max}\), so \autoref{eq:chain} applies to \(T\). By the second condition its outer terms are equal. Every increment of \(\Phi\) along any order therefore equals the corresponding \(\Delta_e(T)\), and \(\sum_{e\in T}\Delta_e(T)=W^{\max}-A_0\). The third condition gives \(\Gamma(T)=0\). By \autoref{eq:interactions}, \(D(T)=W^{\max}-2A_0\). Since \(K^*\ge D(T)\) and, by \autoref{th:paths}, \(K^*\le W^{\max}-2A_0\), equality holds.
\end{proof}

\textbf{A shared supplier.} In the left panel of \autoref{fig:shared}, let \(g=1/2\). With one private trade at its highest gain and the other at its lowest, surplus is \(3/2\) and the two partners each earn one, leaving a deficit of \(1/2\). With both trades at their highest gains, surplus is two and each trade contributes only \(1/2\) at the margin. The deficit is zero. Thus \(K^*=1/2\), below the bound of one. Each trade adds one to public surplus when introduced first but only \(1/2\) when added last, violating the second condition of \autoref{prop:equality}. With just one private pair and a public fallback of gain \(0\le g<1/2\) for its buyer, all three conditions hold and \(K^*=1-2g\).

\textbf{A public trade across two private pairs.} Keep the two private pairs with unit intervals, but give buyer 2 a single public trade with seller 1 worth \(g\ge0\). Either private trade displaces this public trade. With zero, one, or two private trades at favorable reports, the maximum surpluses are \(g\), \(\max\{1,g\}\), and \(\max\{2,g\}\), respectively. Here \(\Gamma(T)=0\) for every \(T\). Evaluating \autoref{eq:interactions} at these profiles gives
\[
 K^*=\begin{cases}2 & 0\le g\le1,\\ [6-4g]_+ & g>1.\end{cases}
\]
For \(g=1/2\), the two private trades are complements. Together they generate surplus two and each has marginal contribution one. The deficit is two, while the benchmark \(F(T)-2F(\varnothing)\) is one.

Now restrict each private buyer's interval to \([0.9,1]\), keeping both cost intervals at \([0,1]\) and \(g=1/2\). Narrowing the intervals cannot increase the budget (\autoref{lem:restriction}). The surpluses with zero, one and two favorable trades are still \(1/2,1,2\). With both favorable each buyer's rent is capped at \(0.1\), while each seller earns one. The signed deficit is \(1/5\), compared with \(-0.4\) with one favorable trade and \(-0.5\) with neither. The budget falls from two to one fifth even though the marginal contributions are unchanged.

\textbf{Can private gains count toward public surplus?} Return to the right panel of \autoref{fig:shared}, with both buyers' value intervals on their own private trades restored to \([0,1]\). On the cross trade, fix the seller's cost at zero and let the buyer privately report a value in \([1,2]\). Every trade is now private, so \autoref{cond:public-path} holds and \(A_0=0\). At the lowest gains the cross trade yields one, giving \(F(\varnothing)=1\), while \(W^{\max}=2\). Fixing the cross trade's value at one gives the opening market, which needs a budget of two. By \autoref{lem:restriction}, \(K^*\ge2\) on the full interval, and by \autoref{th:paths}, \(K^*\le2\). Using \(F(\varnothing)\) in place of \(A_0\) would give a budget bound of zero. The two original private trades satisfy the conditions of \autoref{prop:equality}: each adds one to public trade alone and contributes one when added last.

\textbf{A guaranteed trade with private terms.} There are two buyers and two sellers. On trade \((b_1,s_1)\), buyer value and seller cost range over \([0,1]\). The public trade \((b_2,s_1)\) yields one. On trade \((b_2,s_2)\), the buyer's value is one and the seller privately knows her cost \(t\in[0,1/2]\). Public surplus is one and maximum surplus is two. Only the first trade can have a negative gain. The other private trade always yields at least one half.

Write \(x\) for the gain on \((b_1,s_1)\). Market surplus is \(1+[x-t]_+\). Either partner on the first trade can reduce surplus to one by making her worst report. Seller~2 can reduce surplus to \(1+[x-1/2]_+\). The minimum signed deficit, the sum of these three rents less surplus, is therefore \(2[x-t]_+-[x-1/2]_+-1\). Its maximum is \(1/2\), attained at \(x=1,t=0\). If seller~2's cost is known and fixed at either endpoint, efficient trade is self-financing. In that case only one trade has private terms and public surplus is at least half the largest attainable surplus.

A path test applied only to trades with nonpositive minimum gains would have no pair to check in this example. Applied to both private trades, it finds the public edge \((b_2,s_1)\). \autoref{th:paths} counts the always-profitable trade as private because seller~2 can vary her cost report. Treating it as public would miss the path and the seller's information rent.

\section{Replacement trades and prices}\label{sec:matching}

The same alternative can limit both partners' rents. For the private pair in \autoref{cor:one}, replacing its trade at the highest gain recovers \(A_0-B_0\) whenever that trade is efficient. I now allow every trader to have several private opportunities.

\subsection{Replacing a trade}

Consider a matching \(M\) at its supporting profile \(s^M\). Write \(\M^*\) for the matchings that maximize surplus at their own supporting profile, including ties. \autoref{lem:network} implies that a matching is efficient somewhere exactly when it belongs to \(\M^*\). Set \(H_M=\sum_{e\in M}u_e\) and let \(w_M(N)\) denote the weight of matching \(N\) at \(s^M\).

For \(M\in\M^*\) and \(e\in M\), dropping \(e\) and retaining the other trades yields \(H_M-u_e\). The \emph{replacement value} of \(e\) is the additional surplus recovered by optimally reassigning partners after its removal, given by
\begin{equation}\label{eq:loss}
 r_e(M)=\max_{N\in\M:\ e\notin N} w_M(N)-(H_M-u_e).
\end{equation}
Since \(M\) is optimal and \(M\setminus\{e\}\) is feasible, \(0\le r_e(M)\le u_e\).

When one partner on \(e\in M\) switches to her lowest type at \(s^M\), the gain on \(e\) falls to \(a_e=\underline b_e-\underline c_e\) if the buyer switches and to \(z_e=\bar b_e-\bar c_e\) if the seller switches. Write \(E^+=\{e:l_e>0\}\) for the trades with guaranteed positive gains.

\begin{theorem}[Financing a trading network]\label{th:matching}
The minimum outside budget for efficient matching is
\begin{equation}\label{eq:replacement}
K^*=\left[\max_{M\in\M^*}\sum_{e\in M}\kappa_e(r_e(M))\right]_+,
\qquad \kappa_e(r)=u_e-\max\{a_e,r\}-\max\{z_e,r\}.
\end{equation}
For every \(M\in\M^*\) and \(e\in M\), the replacement value \(r_e(M)\) can be attained by switching trades along a single alternating path or cycle containing \(e\). Every newly used trade on that path or cycle can be chosen from \(E^+\).
\end{theorem}

\begin{proof}
At \(s^M\), a matched buyer who reports her lowest type changes only the weight of her own edge \(e\). Among matchings using \(e\), the best welfare falls to \(H_M-u_e+a_e\). Among matchings avoiding \(e\), the best welfare remains \(H_M-u_e+r_e(M)\). Her rent in \autoref{lem:network} is the difference between \(H_M\) and the larger of these values, or \(u_e-\max\{a_e,r_e(M)\}\). The seller's lowest type gives rent \(u_e-\max\{z_e,r_e(M)\}\). An unmatched trader is already at her lowest type. Subtracting the surplus \(u_e\) of each trade from the two rents gives \(\kappa_e\). \autoref{eq:replacement} then follows from \autoref{lem:network}.

Choose an optimal matching avoiding \(e\) and drop any off-\(M\) edges of nonpositive weight. The symmetric difference with \(M\) consists of vertex-disjoint alternating paths and cycles. Switching \(M\) along any one component produces a matching and cannot improve on \(M\). On each component other than the one containing \(e\), revert to \(M\). This weakly improves the alternative while still avoiding \(e\), and hence preserves optimality. The remaining component has the stated form, including the possibility that it consists only of the deleted edge.
\end{proof}

To evaluate \autoref{eq:loss} along an alternating path or cycle, add the lowest gains of the newly used trades and subtract the highest gains of the displaced trades other than \(e\). Take the largest of these values over feasible switches. The same replacement is available when either endpoint reports its lowest type. It can therefore reduce both rents. The thresholds \(a_e,z_e\) determine whether the replacement reduces neither rent, one rent or both.

The replacement value also determines how much the buyer pays and how much the seller receives under the deficit-minimizing transfers. If the rule selects \(M\) at \(s^M\), the buyer's charge and the seller's receipt on each trade \(e\in M\) are, respectively,
\[
 p_e^B=\underline c_e+\max\{a_e,r_e(M)\},\qquad
 p_e^S=\bar b_e-\max\{z_e,r_e(M)\}.
\]
These follow by subtracting the buyer's rent from her value and adding the seller's rent to her cost. Their difference \(p_e^S-p_e^B\) is the trade's contribution to the deficit in \autoref{th:matching}. The buyer's charge is the infimum in \autoref{th:critical}, and the seller's receipt is the negative of her charge.

When every private trade has nonpositive minimum gain, its two worst reports make it dispensable. For \(T\) the private part of \(M\in\M^*\), returning \(e\in T\) to those reports then has the same welfare effect as forbidding it. Recall that \(\Phi(T)\) is the sum of the highest gains on \(T\) and the best public surplus available after removing their endpoints. Here \(F(T)=\Phi(T)\), and \(F(T\setminus\{e\})=\max_{S\subseteq T\setminus\{e\}}\Phi(S)\). Thus \(\Delta_e(T)=u_e-r_e(M)\). Since \(u_e-d_e^B=a_e\) and \(u_e-d_e^S=z_e\), the exact relation in replacement values is
\[
 D(T)=2\sum_{e\in T}\Delta_e(T)-\Phi(T)
       -\underbrace{\sum_{e\in T}\bigl([a_e-r_e(M)]_++[z_e-r_e(M)]_+\bigr)}_{\Gamma(T)} .
\]
In particular, \(a_e,z_e\le0\) for every private trade suffices for \(\Gamma(T)\) to vanish for all \(M\in\M^*\). For a trade that remains profitable even at its worst reports, returning its reports to those endpoints may preserve some of its surplus. The definition using \(F(T\setminus\{e\})\) covers that case as well.

\textbf{Relation to pivot payments.} Let \(W_{-i}\) denote maximum surplus with trader \(i\) absent, and \(\D^{\rm piv}\) the deficit with the usual pivot charges. Leaving \(i\) unmatched is always feasible, so \(m_i\ge W_{-i}\). At any profile, \autoref{eq:deficit} gives
\[
\D=\D^{\rm piv}-\sum_i(m_i-W_{-i}).
\]
In the single-object trading environments studied by \citet{DLM22}, their price-gap result describes the first term. The second term vanishes when each trader has a type at which excluding her is efficient given the other reports. On restricted intervals that term can be strictly positive. For example, a separate buyer and seller with guaranteed gains can finance other transactions. The clearinghouse can therefore face a smaller deficit than under pivot charges even at the same reports.

\subsection{Adding a trading opportunity}

A new trade can raise efficient surplus. Can it also reduce the budget by improving the replacements available to existing partners? The answer depends on what the trade yields at its least favorable reports.

\begin{corollary}\label{cor:monotone}
Adding a feasible trade with nonpositive minimum gain, while preserving the reporting intervals on existing trades, weakly increases the minimum outside budget for efficient matching.
\end{corollary}
\begin{proof}
Let \(f\) denote the new trade. At the profile supporting any matching from the original network, \(f\) has its lowest gain. The new edge can be dropped without reducing welfare, including after any selected edge is forbidden. Thus all old candidates for the maximum in \autoref{eq:replacement} and their signed deficits remain available. New matchings can increase the maximum.
\end{proof}

For example, give a buyer a public supplier worth \(1/4\). Add a second supplier with value and cost intervals \([0,1]\). Maximum surplus rises from \(1/4\) to one, yet the budget rises from zero to \(1/2\) (\autoref{cor:one}). Adding the public option to the private trade instead cuts the required budget from one to \(1/2\).

\subsection{Who has the right to the fallback?}

With a public fallback worth \(1/2\) for the original buyer in \autoref{cor:one} and \(w=1\), the market finances itself. Yet the private trade, efficient at \((1,0)\), would lose one if evaluated at \((0,1)\). The sufficient test in \citet[Theorem~3(1)]{Yenmez} therefore fails.

So far only participants have had access to the fallback. Now suppose its buyer can instead obtain \(o\) by declining participation. A participating buyer gives up \(o\) even if unmatched.

\begin{corollary}[Competing and separate trades]\label{cor:fallback}
Suppose there are two feasible trades. On the first, buyer value and seller cost range over \([0,1]\). Let \(g\ge0\) denote the known gain in part (1) and the minimum gain in part (2). The buyer on the second trade can obtain \(o\in[0,g]\) by declining participation. All other outside payoffs are zero.
\begin{enumerate}
\item If a zero-cost supplier offers the original buyer a fallback of known value \(g\), the minimum outside budget for efficient trade is \([1-2g+o]_+\).
\item If the second trade involves a separate pair and its minimum gain is \(g\), the minimum outside budget for efficient trade is \([1-g+o]_+\).
\end{enumerate}
\end{corollary}
\begin{proof}
Reducing the charge to the buyer with the outside option by \(o\) at every profile preserves incentives and raises her utility by \(o\). Reversing the adjustment restores the problem with zero outside payoffs. Thus the minimum signed deficit rises by exactly \(o\) at every profile.

Let \(b,c\) be the first pair's value and cost. With a shared buyer, net surplus is \(W(b,c)=\max\{g,b-c\}-o\). Either partner's worst report leaves \(g-o\), so the deficit is \(\max\{g,b-c\}-2g+o\). Maximizing and taking the positive part gives the result, also for \(g>1\). 

With disjoint pairs, an agent's lowest report affects welfare only in her own pair. Utilities under \autoref{lem:budget} therefore depend only on local reports, and signed deficits add. The first pair has maximum deficit one. Let \(\underline b'\) be the second buyer's lowest value and \(\bar c'\) the second seller's highest cost. Since \(g=\underline b'-\bar c'\ge o\), trade always yields at least the sum of their outside payoffs. Charging its buyer \(\underline b'-o\) and paying its seller \(\bar c'\) yields the optimal charges in \autoref{eq:transfers} when it trades, and a constant signed deficit \(-(g-o)\). Ties can be settled in favor of trade.
\end{proof}

With a shared buyer, the clearinghouse can collect \(g-o\) for access to the fallback. The buyer's incremental value \(b-g\) ranges over \([-g,1-g]\), which overlaps the seller's cost interval by \([1-g]_+\). Thus the budget is \(\big[[1-g]_+-(g-o)\big]_+\). Pay the fallback supplier zero and settle ties in favor of the private trade. When \(b-c\ge g\), charge the buyer \(c+g-o\) and pay the original seller \(b-g\). Otherwise charge the buyer \(g-o\) and pay the original seller zero. For \(0\le g\le1\), sharing the buyer lowers the maximum signed deficit by \(g\) at the same outside payoff. The saving in outside funds can be smaller. At \(g=3/4\) and \(o=0\), the separate market needs \(1/4\), while the shared market needs zero.

\Needspace{13\baselineskip}
\section{Conclusion}

An unused backup carrier can help a freight exchange finance a delivery. The public alternative limits what both the shipper and the original carrier can claim. With several loads, however, each trader along a chain can claim the same unit of additional surplus. The path condition identifies exactly when public deliveries yielding half the largest attainable surplus guarantee self-financing for all trading terms.

Adding a delivery whose gain can be negative may raise surplus, but it cannot reduce the required budget if the other reporting intervals stay fixed. An exchange that can contract with only a few backup carriers therefore faces a design question. Which shippers should have access to each carrier to minimize the budget needed for efficient trade?

\Needspace{9\baselineskip}
\appendix
\setcounter{lemma}{0}\renewcommand{\thelemma}{A.\arabic{lemma}}\expandafter\def\csname theHlemma\endcsname{A.\arabic{lemma}}
\setcounter{proposition}{0}\renewcommand{\theproposition}{A.\arabic{proposition}}\expandafter\def\csname theHproposition\endcsname{A.\arabic{proposition}}
\setcounter{theorem}{0}\renewcommand{\thetheorem}{A.\arabic{theorem}}\expandafter\def\csname theHtheorem\endcsname{A.\arabic{theorem}}
\setcounter{equation}{0}\renewcommand{\theequation}{A.\arabic{equation}}\expandafter\def\csname theHequation\endcsname{A.\arabic{equation}}

\section{Efficient implementation in general allocation problems}\label{sec:general}

\subsection{The minimum deficit}

There are \(n\ge2\) agents and a finite set \(A\) of allocations with publicly known costs \(C(a)\). The type space \(\Theta=\prod_i\Theta_i\) is a product of compact connected subsets of Euclidean spaces. Agent \(i\)'s value \(v_i(a,\theta_i)\) is continuous in her type and measured relative to her outside payoff. A status quo \(0\in A\) has zero cost and zero value for every agent.

Let \(V(a,\theta)=\sum_i v_i(a,\theta_i)-C(a)\) and \(W(\theta)=\max_a V(a,\theta)\). The efficient rule \(a(\theta)\) selects a maximizer, breaking ties by a fixed order. Agent \(i\)'s net utility is \(v_i(a,\theta_i)-p_i\) at charge \(p_i\). As in \autoref{sec:half-surplus}, implementation requires dominant strategies and ex post participation. The signed deficit is \(C(a(\theta))-\sum_i p_i(\theta)\). The smallest nonnegative budget covering it at every profile, minimized over implementing mechanisms, is \(K^*\).

\begin{lemma}\label{lem:restriction}
Any outside budget sufficient to implement an allocation rule on \(\Theta\) also suffices for its restriction to a product subdomain \(\Theta'\subseteq\Theta\). In particular, \(K^*(\Theta')\le K^*(\Theta)\).
\end{lemma}

\begin{proof}
Keep the allocation and charges at every report profile in \(\Theta'\). Each deviation available on \(\Theta'\) was available on \(\Theta\), so truthful reporting remains a dominant strategy. The participation and budget constraints already hold at each retained profile. If the rule is efficient, its choice still maximizes surplus at each such profile.
\end{proof}

Write \(\D(\theta)\) for the minimum signed deficit among mechanisms implementing the efficient rule in dominant strategies with ex post participation. Let \(m_i(\theta_{-i})=\min_{t_i}W(t_i,\theta_{-i})\) be the least surplus attainable by varying only agent \(i\)'s report. The next lemma applies the transfers of \citet{Groves} and includes public cost in the budget identity of \citet{Yenmez}.\footnote{In his Bayesian model, \citet[Theorem~2]{Williams99} shows that every efficient, incentive-compatible mechanism gives the same interim payoffs as some Groves mechanism. \citet[Theorem~1]{KP} derive transfers that maximize expected revenue among efficient Bayesian mechanisms with interim participation.}

\begin{lemma}[Budget identity]\label{lem:budget}
At every profile \(\theta\), the minimum signed deficit is
\begin{equation}\label{eq:deficit}
\D(\theta)=(n-1)W(\theta)-\sum_i m_i(\theta_{-i}).
\end{equation}
One Groves mechanism attains this deficit at every profile and gives each agent \(i\) net utility \(W(\theta)-m_i(\theta_{-i})\). The minimum outside budget is \(K^*=\max\{0,\max_\theta\D(\theta)\}\).
\end{lemma}

\begin{proof}
For any functions \(h_i(\theta_{-i})\), charge agent \(i\)
\begin{equation}\label{eq:transfers}
p_i(\theta)=v_i(a(\theta),\theta_i)-W(\theta)+h_i(\theta_{-i}).
\end{equation}
At any report, the agent's payoff at her true type is total surplus at the chosen allocation, evaluated at her true type and others' reports, less \(h_i\). Truth therefore maximizes her payoff. Each agent has a connected set of value vectors in \(\mathbb R^A\), as it is the continuous image of a connected type space. Applied to each agent with the others' reports held fixed, revenue equivalence for finite deterministic alternatives therefore puts every dominant-strategy payment rule for this allocation rule in the form \autoref{eq:transfers} \citep[Corollary~3]{Chung}. See also \citet[Lemma~1]{Yenmez}. Public cost enters the surplus at every allocation as a known constant. The formula for a truthful agent's utility implies individual rationality exactly when \(h_i(\theta_{-i})\le m_i(\theta_{-i})\). Taking equality for every agent maximizes each charge pointwise. Substitution in the budget gives \autoref{eq:deficit}. Continuity and compactness give the extrema. The expression uses only \(W\), and hence is independent of efficient tie-breaking.
\end{proof}

In a trading network with independent types, relaxing ex post participation to interim participation can reduce the outside budget (Online Supplement, \hyperref[sec:scalar]{Section~\ref*{sec:scalar}}) without changing the minimum expected signed deficit. Retain dominant strategies and require nonnegative expected utility at every type. Consider a buyer whose values are all at their lower endpoints or a seller whose costs are all at their upper endpoints. For such a trader \(i\), surplus equals \(m_i(\theta_{-i})\) whatever the others report, so her utility is \(m_i-h_i\) by \autoref{eq:transfers}. By independence, interim participation at this type requires \mbox{\(\mathbb E[h_i]\le\mathbb E[m_i]\)}. The ex post choice \(h_i=m_i\) attains this bound for every trader.

\subsection{Locating the worst deficit}

For an allocation \(a\), call \(s_i^a\) a \emph{supporting type} if
\begin{equation}\label{eq:support}
v_i(a,s_i^a)-v_i(b,s_i^a)\ \ge\
v_i(a,t_i)-v_i(b,t_i)
\quad\text{for every \(b\in A\) and \(t_i\in\Theta_i\).}
\end{equation}
The inequalities concern cardinal differences. An agent can rank \(a\) first at a type that fails \autoref{eq:support}. Conversely, an agent may always prefer another allocation and still have a supporting type for \(a\). Write \(s^a=(s_i^a)_i\). Call \(\ell_i\) a \emph{lowest type} if it minimizes \(v_i(b,\cdot)\) for every \(b\).

\begin{proposition}[One profile per allocation]\label{th:profiles}
Suppose every agent has a supporting type for each allocation. If \(a\) is efficient at \(\theta\), then \(a\) is efficient at its supporting profile \(s^a\) and \(\D(\theta)\le\D(s^a)\). Hence
\begin{equation}\label{eq:corners}
K^*=\left[\max_{a\in A}\D(s^a)\right]_+ .
\end{equation}
For each agent \(i\) and all reports \(\theta_{-i}\), the type \(s_i^0\) supporting the default minimizes \(W(t_i,\theta_{-i})\) over \(t_i\). Given the supporting types, at most \((n+1)|A|\) welfare evaluations suffice to compute \(K^*\).
\end{proposition}

\begin{proof}
Fix \(\theta\) at which \(a\) is efficient. Set \(\delta_j=v_j(a,s_j^a)-v_j(a,\theta_j)\). By \autoref{eq:support}, the change in agent \(j\)'s value at any \(b\) is at most \(\delta_j\). Thus \(a\) remains a maximizer and
\(W(s^a)-W(\theta)=\sum_j\delta_j\).
For any agent \(i\) and report \(r_i\), maximizing over \(b\) gives
\[
W(r_i,s^a_{-i})\le W(r_i,\theta_{-i})+\sum_{j\ne i}\delta_j .
\]
Minimize both sides over \(r_i\) and sum over \(i\). The sum of the changes in the \(m_i\)'s is at most \((n-1)\sum_j\delta_j\), the change in the first term of \autoref{eq:deficit}. Hence \(\D(\theta)\le\D(s^a)\). Every profile has an efficient allocation and every constructed profile is admissible, giving \autoref{eq:corners}. Since the default has constant value zero, the supporting-type inequality in \autoref{eq:support} for the default says that \(s_i^0\) minimizes the value of every allocation. Substitution gives the stated count.
\end{proof}

In bilateral trade with ambiguity-averse agents, \citet[p.~985]{Wolitzky} checks budget feasibility for a class of double auctions at the highest buyer value and lowest seller cost. Here a supporting profile depends only on individual value differences and the allocation. Changing public costs can change which of these profiles is most demanding, while leaving the list itself intact. Multiple allocations can share a supporting profile, and allocations that are never efficient can be dropped. The list can be large in markets with many feasible allocations.

The comparison remains valid when \autoref{eq:support} is imposed only on pairs of allocations that are efficient somewhere. Every welfare maximum in the proof may be taken over this smaller set. A supporting type for the default, however, can disappear. For example, give each of two agents values \(t_i\) and \(1-t_i\) for two costless programs, with \(t_i\in[1/5,4/5]\). Both programs have supporting endpoint types relative to one another and the default is never efficient. No type minimizes both values. When the other agent reports \(1/2\), minimizing welfare requires the interior report \(1/2\). The smaller family of supporting profiles still locates the worst deficit, but the calculation of \(m_i\) can require minimization.

\textbf{Why the assumptions matter.} Revenue equivalence can fail on disconnected domains. With buyer value and seller cost in \(\{0,1\}\), an offer to trade at price \(1/2\) implements every strictly profitable trade and covers its cost. At the profile \((1,0)\), \autoref{eq:deficit} would instead give a deficit of one. Both supporting types and lowest types exist here. In a continuous interval, arbitrarily close types at a trading threshold discipline transfers. \citet{KOM} give a shortest-path approach to minimum budgets on finite domains.

Even a connected interval domain with a lowest type can require an interior budget test. Two agents have types \(t,s\in[0,1]\). A joint service costs \(1/2\) and gives them gross values \(t,s\). Serving agent 1 alone costs one and gives her \(2t\). The symmetric service for agent 2 gives her \(2s\) at cost one. Thus
\[
W(t,s)=\max\{0,t+s-1/2,2t-1,2s-1\}.
\]
Both lowest types are zero and \(W(t,0)=[2t-1]_+\). A positive deficit requires joint service. Its deficit is
\(\min\{t,1-t\}+\min\{s,1-s\}-1/2\).
Every endpoint profile covers cost, yet the unique worst profile is \((1/2,1/2)\) and requires \(1/2\). The scalar type here prices three service levels, \(0,1,2\). For joint service the type that maximizes its advantage over no service and the type that maximizes its advantage over solo service are opposite endpoints.

\subsection{When the necessary test is exact}

Each allocation now specifies a personal assignment for each agent, whose value depends only on her own assignment and type. \citet[Theorem~3]{Yenmez} gives a sufficient test based on the value of the selected allocation at every other profile and a necessary test based on the lowest values consistent with retaining each assignment. I show when the latter test is exact.

In a single-parameter auction the payment identity of \citet{Myerson81} gives the threshold payment for a deterministic winner when losing yields zero utility. With several assignments, truthfulness bounds differences between attainable menu prices \citep{BCLMNS}. Reports securing the same assignment must face the same charge. Participation thus bounds that charge by the infimum value the agent can report while retaining the assignment. With freely varying values, one mechanism attains all these bounds, even if no report secures the outside assignment.

\Needspace{14\baselineskip}
\begin{theorem}[The charge for retaining an assignment]\label{th:critical}
Suppose each agent's values for her personal assignments range freely over closed, bounded intervals, with value zero for her outside assignment. At every profile \(\theta\), the largest charge to agent \(i\) among mechanisms implementing the efficient rule in dominant strategies with ex post participation is the infimum \(\lambda_i(\theta)\) of the values she can report for her assignment while retaining it, where she may vary her whole report and the other agents' reports are held fixed. One mechanism attains all these charges simultaneously.

The efficient rule admits self-financing implementation if and only if
\[
C(a(\theta))\le \sum_i\lambda_i(\theta)\qquad\text{at every profile }\theta .
\]
More generally, an outside budget \(K\) suffices if and only if \(C(a(\theta))-\sum_i\lambda_i(\theta)\le K\) at every profile.
\end{theorem}

\begin{proof}
Fix \(i,\theta_{-i}\), and write \([L_{ix},U_{ix}]\) for agent \(i\)'s value interval for assignment \(x\). For each feasible personal assignment \(y\), let \(F_y\) be the maximum of the other agents' total value less public cost over allocations giving \(i\) that assignment. Welfare as a function of her report is \(\max_y\{t_i(y)+F_y\}\). At the all-low report this equals \(m=\max_y\{L_{iy}+F_y\}\), its minimum. When \(x\) is selected, the optimal charge is \(m-F_x\). Any report retaining \(x\) must give it a value of at least \(m-F_x\), since welfare is at least \(m\).

Put all other coordinates at their lower endpoints. Since \(m-F_x\ge L_{ix}\), every admissible value for \(x\) strictly above \(m-F_x\) makes \(x\) strictly preferable in surplus to each other personal assignment. If \(m-F_x<U_{ix}\), such values approach the bound from above. If \(m-F_x=U_{ix}\), the original report selects \(x\) and attains the bound. Selection at the original report rules out \(m-F_x>U_{ix}\). Hence equality holds even when ties determine the assignment at the threshold. Summing the optimal charges gives the budget test.
\end{proof}

With zero public cost, the self-financing condition is exactly the necessary test in \citet[Theorem~3(2)]{Yenmez}. The proof uses only the all-low vector and the ability to vary the value of any one assignment throughout its interval while leaving all other values at their lower endpoints. Thus the result also holds on a connected domain inside the box that contains those line segments. For example, a constraint \(t_i(x)+t_i(y)\le1\) on two values in \([0,1]\) preserves the conclusion.

The necessary test can pass at every profile and still understate the budget when values for different assignments must move together. Consider two residents with scalar types \(t_i\in[0,1]\). A basic service gives each resident \(t_i\) at zero cost, and an expanded service gives each \(2t_i\) at cost \(3/2\). The default gives everyone zero. Equivalently, the supplier owns four units of a private good and can deliver zero, one, or two units to each resident, with equal deliveries required. Each resident values only her own units. The supplier incurs an opportunity cost of \(3/2\) only when all four units are delivered. This is a finite set of private allocations as in \citet{Yenmez}. Represent the cost by a third agent of known type whose value is \(-3/2\) for expanded service and zero otherwise, as in the zero-public-cost formulation. The expanded service is efficient when \(t_1+t_2\ge3/2\), settling ties in its favor. Each resident who retains this assignment must report a type at least \(3/2-t_j\ge1/2\), hence an assigned value of at least one. Together the two lowest retained values cover \(3/2\). The other outcomes cost zero, so the necessary test passes at \emph{every} profile. Yet each resident's option to take basic service limits her charge. Fix the other resident's report at one. A resident who reports zero receives basic service, which she values at zero, so ex post participation limits her charge to zero. At type \(1/2\) she receives expanded service, worth \(1/2\) more to her than basic service, so truthfulness limits her charge to \(1/2\). Her charge is the same when she reports one. At \((1,1)\) welfare is \(5/2\) and either resident's worst report leaves welfare one. Each can be charged only \(2-(5/2-1)=1/2\), while the supplier must receive \(3/2\). Writing \(s=t_1+t_2\), the signed deficit is zero under basic service and \(s-3/2\) under expanded service, since either resident can still secure basic service for the other by reporting zero. The minimum outside budget is exactly \(1/2\).

\clearpage
\markboth{M. BUMIN YENMEZ}{ONLINE SUPPLEMENT}
\thispagestyle{firstpage}
\global\topskip=42pt\relax
\hypertarget{supplement.start}{}
\pdfbookmark[0]{Online Supplement}{supplement}
\setcounter{section}{0}
\renewcommand{\sectionname}{}
\renewcommand{\thesection}{S.\arabic{section}}
\renewcommand{\theHsection}{S.\arabic{section}}
\setcounter{proposition}{0}
\renewcommand{\theproposition}{S.\arabic{proposition}}
\expandafter\def\csname theHproposition\endcsname{S.\arabic{proposition}}
\setcounter{corollary}{0}
\renewcommand{\thecorollary}{S.\arabic{corollary}}
\expandafter\def\csname theHcorollary\endcsname{S.\arabic{corollary}}

\makeatletter
\begingroup
\def\@title{Online Supplement to\\ Self-Financing Efficient Trade in Networks}
\def\authors{M. Bumin Yenmez}
\let\contribs\@empty
\@settitle
\@setauthors
\normalsize
\vskip\dimexpr34pt-\baselineskip\relax
\endgroup
\makeatother

I give a computational test for matching, consider common values across partners and apply the budget formula to production and public projects. I maintain efficiency, dominant strategies and ex post participation. Write \(K^*\) for the least nonnegative budget covering the deficit at every profile. Let \([x]_+=\max\{x,0\}\).

\textbf{Budget calculation.} For a finite set of allocations and a product of reporting domains, let \(W(\theta)\) be maximum total value less public cost at profile \(\theta\). Write \(m_i(\theta_{-i})=\min_{t_i}W(t_i,\theta_{-i})\). Under the assumptions of \autoref{sec:general}, one mechanism gives every agent her minimum rent \(W(\theta)-m_i(\theta_{-i})\) at every profile (\autoref{lem:budget} of the paper). The minimum signed deficit is the sum of these rents less \(W(\theta)\).

A profile supports an allocation if each agent's value for that allocation relative to every alternative is as high as possible. When every allocation has a supporting profile, it suffices to maximize the minimum signed deficit over these profiles and take the positive part (\autoref{th:profiles} of the paper).

\section{Matching with guaranteed trades}\label{app:guaranteed}

Buyers and sellers form a bipartite graph \(G\). Each can trade at most once. Unmatched traders have value zero and surplus is the sum of gains on matched edges. On edge \(e\), buyer value and seller cost vary freely in \([\underline b_e,\bar b_e]\) and \([\underline c_e,\bar c_e]\). The highest gain is \(u_e=\bar b_e-\underline c_e\) and the lowest is \(l_e=\underline b_e-\bar c_e\). At the profile supporting a matching \(M\), gains are highest on \(M\) and lowest elsewhere. Write \(E^+=\{e:l_e>0\}\) for the trades with guaranteed positive gains, including public trades with positive gains.

Call a matching \(M\) supported if it is efficient at its supporting profile. For \(e\in M\) in a supported matching let \(r_e=r_e(M)\) be the surplus recovered by optimally reassigning traders with \(e\) forbidden, relative to keeping the other trades of \(M\) in place. \autoref{th:matching} of the paper gives the contribution of \(e\) to the minimum signed deficit as
\[
 \kappa_e(r_e)=u_e-\max\{a_e,r_e\}-\max\{z_e,r_e\},\qquad
 a_e=\underline b_e-\underline c_e,\quad z_e=\bar b_e-\bar c_e.
\]
One can choose a best replacement using only edges of \(E^+\) as new trades. Once the assignments of traders with access to these trades are fixed, the other traders can be evaluated using the overlap of each buyer's value interval with the corresponding seller's cost interval,
\[
\omega_e=\pos{\min\{\bar b_e,\bar c_e\}-\max\{\underline b_e,\underline c_e\}}.
\]
Let \(I\) be the traders incident to the guaranteed trades \(E^+\). Consider any matching \(P\) in which every edge touches \(I\), including the empty matching. Call \(P\) a \emph{candidate} if it is efficient at its supporting profile in the restricted market \(P\cup E^+\). Write \(D_I(P)\) for the minimum signed deficit there at that profile. It is the sum of the edge contributions \(\kappa_e(r_e)\) in the restricted market.

After removing \(I\) and all traders matched by \(P\) from the original network, let \(\nu_\omega(G_P)\) be the maximum weight of a matching in the remaining graph \(G_P\), with each trade weighted by its overlap \(\omega_e\).

\begin{proposition}[Self-financing and guaranteed trades]\label{prop:local}
Efficient matching admits self-financing implementation if and only if, for every candidate \(P\), net receipts from the market \(P\cup E^+\) cover the maximum sum of interval overlaps in the remaining graph \(G_P\). The minimum outside budget is
\[
K^*=\left[\max_{P\ {\rm candidate}}\{D_I(P)+\nu_\omega(G_P)\}\right]_+ .
\]
\end{proposition}

\begin{proof}
Decompose a supported matching \(M\) into its edges \(P\) touching \(I\) and its remaining edges \(R\). In the supporting profile, an off-\(M\) edge outside \(E^+\) has nonpositive weight and can be omitted in every welfare or replacement calculation. The surviving graph consists of \(P\cup E^+\) and the isolated edges of \(R\). Hence \(P\) must pass the candidate test and its contributions are exactly \(D_I(P)\). For \(e\in R\), \(u_e\ge0\), \(l_e\le0\), and \(r_e(M)=0\). Therefore
\[
\kappa_e(0)=u_e-[a_e]_+-[z_e]_+
=\min\{\bar b_e,\bar c_e\}-\max\{\underline b_e,\underline c_e\}=\omega_e.
\]
Even a trader in \(I\) left unmatched by \(P\) must be excluded from the residual graph, since any trade using that trader would belong to \(P\). The edges of \(R\) lie in \(G_P\), so their combined contribution is at most \(\nu_\omega(G_P)\). Conversely, for any candidate \(P\), choose a maximum-overlap matching \(R\) in \(G_P\) and discard zero-weight edges. Each retained edge has \(u_e>0\). At the profile supporting \(P\cup R\) the same decomposition holds, so \(P\cup R\) is efficient and attains \(D_I(P)+\nu_\omega(G_P)\).
\end{proof}

When \(E^+=\varnothing\), the only candidate is the empty matching, giving \(K^*=\nu_\omega(G)\). Even in a dense network, the largest sum of overlaps over feasible matchings is enough to cover the deficit at every profile. A profile that isolates the trades of a maximum-overlap matching attains this bound. With all intervals equal to \([0,1]\), \(K^*\) is the maximum number of simultaneous trades.

For rational endpoints, the test takes polynomial time for any fixed number \(|I|\) of traders incident to guaranteed gains. Specify for each of those traders an incident edge or the decision to remain unmatched, retaining consistent choices. There are at most \((|E|+1)^{|I|}\) lists. Each requires polynomially many maximum-weight matching computations to check candidacy, compute replacements, and evaluate the residual graph. This bound leaves the unrestricted polynomial-time complexity unresolved.

\section{Partner-independent values}\label{sec:scalar}

A trader with a common value across partners can still support an efficient matching by reporting an endpoint. Since she is indifferent across partners at every report, the relevant welfare comparison removes the trader and all her feasible trades together.

Here trader \(i\)'s value or cost ranges over a single interval of width \(d_i\). For a matching \(M\), the supporting profile gives matched buyers their highest values and matched sellers their lowest costs, with the opposite endpoints for unmatched traders. Let \(\M^*\) consist of matchings efficient at their supporting profiles. For \(M\in\M^*\), write \(V(M)\) for its matched traders, \(H_M\) for surplus at its supporting profile, and \(W_{-i}^M\) for maximum surplus at that profile after removing trader \(i\).

\begin{corollary}[Partner-independent values]\label{cor:scalar}
If each buyer has the same value for every feasible seller and each seller the same cost for every feasible buyer, the minimum outside budget for efficient matching is
\[
K^*=\left[\max_{M\in\M^*}
 \left\{\sum_{i\in V(M)}\min\{d_i,H_M-W_{-i}^M\}-H_M\right\}\right]_+ .
\]
If every trader's interval is \([0,1]\), the minimum outside budget equals the largest number of simultaneous trades.
\end{corollary}
\begin{proof}
For a matched trader \(i\), changing to her worst report lowers the surplus of every matching employing her by \(d_i\) and leaves all other matchings unchanged. Her rent is therefore \(H_M-\max\{H_M-d_i,W_{-i}^M\}\). Unmatched traders are already at their worst reports. Summing rents, subtracting welfare and maximizing over the supporting profiles gives the formula.

For unit intervals, at the supporting profile of any \(k\)-edge matching, only the \(k\) matched buyers have value one and only the \(k\) matched sellers have cost zero. Maximum welfare is \(k\). Removing any matched trader leaves \(k-1\) of the original trades feasible, and no remaining matching contains more than \(k-1\) trades with positive gain. Each matched trader earns one, giving a deficit of \(k\). Hence the minimum outside budget is the largest feasible \(k\).
\end{proof}

When one seller faces one or more buyers, \autoref{cor:scalar} gives a minimum outside budget of one under ex post participation when all intervals are \([0,1]\). For two buyers and one seller with independent uniform types on \([0,1]\), \citet[Table~1]{supp-LHB}, who also require dominant strategies, find a minimum of about \(0.2398\) under interim participation and a VCG benchmark of one.

With heterogeneous intervals, the relevant alternative in the scalar formula is the best matching with the trader removed. In \autoref{th:matching} of the paper, an agent who reports a low value for one partner may still be reassigned to another, so the alternative forbids only the given trade.

\section{An auction that must cover production costs}\label{sec:production}

A producer can supply up to \(Q\) identical units at a known nondecreasing cost \(C(q)\), with \(C(0)=0\). Each of \(n\) buyers has outside payoff zero and can report any nondecreasing value schedule with \(v_i(0)=0\) and \(v_i(q_i)\le H\), where \(H>C(Q)\). The producer can retain excess receipts.

To support an order \(q_i>0\), set the buyer's value to \(H\) for at least \(q_i\) units and zero for fewer. This maximizes the advantage of \(q_i\) over every other quantity. A buyer assigned zero reports zero throughout. I use this profile to calculate the deficit for each partition of total output into orders.

\begin{corollary}[Cost recovery across orders]\label{cor:production}
The minimum outside budget for efficient production is the maximum of zero and the shortfall
\[
L(q_1,\ldots,q_k)=C(q)-\sum_{j=1}^k\big[C(q)-C(q-q_j)\big]
\]
over all partitions of \(q\le Q\) into \(k\le n\) positive integer orders. If there are at least as many buyers as units \((n\ge Q)\), the efficient allocation rule admits self-financing implementation if and only if average cost \(C(q)/q\) is nondecreasing for \(q=1,\ldots,Q\).
\end{corollary}

\begin{proof}
At the supporting profile of a partition, filling the \(k\) orders earns gross value \(kH\) at cost \(C(q)\). Losing any designated buyer's value saves at most \(C(Q)<H\), and extra production cannot reduce cost. Thus maximal welfare is \(kH-C(q)\). Replacing buyer \(j\) with a zero type leaves maximum welfare \((k-1)H-C(q-q_j)\). The optimal charge for that buyer, her value less her minimum rent, equals \(C(q)-C(q-q_j)\), and buyers assigned zero pay nothing. The signed deficit is \(L\), including when extra units can be supplied free and multiple allocations tie. Every partition into at most \(n\) orders is feasible, giving the first claim.

For \(n\ge Q\) the partition of \(q\) into single units is available for every \(q\). Cost recovery requires \(q[C(q)-C(q-1)]\ge C(q)\). For \(q\ge2\), this is equivalent to \(C(q)/q\ge C(q-1)/(q-1)\). Conversely, nondecreasing average cost implies \(C(q-q_j)\le(q-q_j)C(q)/q\), including the case \(q_j=q\). Adding over \(j\) gives \(L\le0\) for every partition.
\end{proof}

\citet{MoulinShenker} study marginal-cost pricing for a binary service with submodular costs. Under the optimal transfers, each buyer here pays at least the cost saved by canceling her order, since the producer can still fill all other orders. At the supporting profile the other buyers place no value on extra units, so the buyer pays exactly the cost saved. With two buyers the partition test reduces to \(C(x+y)\ge C(x)+C(y)\) for all feasible positive orders \(x,y\).

\citet[Corollary~4]{supp-Yenmez} gives a sufficient condition based on nondecreasing marginal costs. In \citet[Example~1]{supp-Yenmez}, the two marginal costs are two and \(x\). The average-cost test gives \((2+x)/2\ge2\), or \(x\ge2\).

Total costs of \(1,4,6\) for one, two and three units have nondecreasing average costs despite a fall in marginal cost. Reduce the last cost to five. With two buyers, cost recovery still holds, since \(1+4=5\). With three buyers, three unit orders raise only \(3(5-4)=3\). The minimum outside budget is two.

\section{Choosing among public projects}\label{sec:projects}

A project costs \(c\ge0\) and each of \(n\) residents values it in \([0,1]\). At the all-high profile welfare is \([n-c]_+\). When one resident reports zero, welfare is \([n-1-c]_+\). The default's all-low profile has deficit zero. These two supporting profiles give
\[
K^*=\begin{cases}
c & 0\le c\le n-1,\\
(n-1)(n-c) & n-1\le c\le n,\\
0 & c\ge n .
\end{cases}
\]
Under the optimal transfers at the all-high profile, each resident pays zero for \(c\le n-1\) and \(c-(n-1)\) for \(n-1<c<n\). \citet{DLM} relate project payments to Lindahl prices. \citet[Section~7.4 and Appendix~E]{supp-LHB} study interim and ex ante participation.

For a finite nonempty menu of mutually exclusive projects \(r\) with costs \(C_r\), let each resident's values vary freely over intervals \([\ell_{ir},h_{ir}]\). Set \(H_r=\sum_i h_{ir}-C_r\), \(d_{ir}=h_{ir}-\ell_{ir}\), and let \(B_{-r}\) be the largest of zero and the other projects' all-low net surpluses. At the profile supporting \(r\), only its values are high. If \(H_r\ge B_{-r}\), resident \(i\)'s lowest report leaves welfare \(\max\{B_{-r},H_r-d_{ir}\}\). Hence
\[
K^*=\left[\max_{r}\left\{(n-1)H_r-\sum_i\max\{B_{-r},H_r-d_{ir}\}\right\}\right]_+ .
\]
Projects with \(H_r<B_{-r}\) contribute nonpositive terms. Whenever the default is efficient, its all-low profile has deficit zero.

\end{document}